\pdfoutput=1
\documentclass[journal]{IEEEtran}
\IEEEoverridecommandlockouts
\usepackage{cite}
\usepackage{amsmath,amssymb,amsfonts}
\usepackage{graphicx}
\usepackage{url}
\usepackage{textcomp}
\usepackage[table]{xcolor}
\usepackage{multirow}
\usepackage{tabularx}
\usepackage{booktabs}
\usepackage{array}

\makeatletter
\def\ps@IEEEtitlepagestyle{%
  \def\@oddhead{\hfil\raisebox{8pt}[0pt][0pt]{\parbox{\textwidth}{\centering\scriptsize\color{black!75} This article has been accepted for publication in \textit{IEEE Transactions on Circuits and Systems for Artificial Intelligence (TCASAI)}, 2027. This is the authors' version which has not been fully edited and content may change prior to final publication.}}\hfil}%
  \def\@evenhead{}%
  \def\@oddfoot{\hfil\raisebox{-6pt}[0pt][0pt]{\parbox{\textwidth}{\centering\scriptsize\color{black!75} \copyright~2027 IEEE. Personal use of this material is permitted. Permission from IEEE must be obtained for all other uses, in any current or future media, including reprinting/republishing this material for advertising or promotional purposes, creating new collective works, for resale or redistribution to servers or lists, or reuse of any copyrighted component of this work in other works.}}\hfil}%
  \def\@evenfoot{}%
}
\makeatother

\begin{document}

\bstctlcite{IEEEexample:BSTcontrol}

\title{A 60.6~mW 0.386~mm$^2$ Automatic Speech Recognition Accelerator with K/V Local Token Merging and Phase-Aware Scheduling}

\author{Tseng-Jen Li and Tian-Sheuan Chang, \textit{Senior Member, IEEE}%
\thanks{This work was supported by the National Science and Technology Council, Taiwan, under Grant 111-2622-8-A49-018-SB, 110-2221-E-A49-148-MY3, 113-2221-E-A49-078-MY3, and 113-2640-E-A49-005. The authors are affiliated with the Institute of Electronics, National Yang Ming Chiao Tung University, Taiwan. (e-mail: ericlee329@gmail.com, tschang@nycu.edu.tw)}%
}

\maketitle

\begin{abstract}
Transformer-based models have revolutionized Automatic Speech Recognition (ASR) with high accuracy, but their deployment on edge devices is severely constrained by both the matrix-multiplication workload and data movement.
This paper presents a low-power ASR accelerator through algorithm and hardware optimizations. The algorithm optimization exploits the sensitivity of Q/K/V inputs to merge tokens within a 16-token local window only on the inputs of the key and value projections (KV-LTM) for workload reduction, while retaining the sensitive inputs of the query projection for better performance. The hardware design minimizes external data access with phase-aware scheduling to schedule
two matrix-multiplication engines in parallel during the KV-LTM phase and in a pipelined manner during the remaining phases, enabling intermediate data forwarding between engines without external memory access. The massive data movement of model weights is reduced by sharing weights among multiple computing blocks in each engine to enable spatial data reuse.
The implementation in a 16-nm process consumes 60.6 mW and occupies a core area of 0.386 mm$^2$ at a 1~GHz clock frequency, with negligible performance loss compared to the software Whisper-Base model.
The proposed accelerator achieves higher energy efficiency and area efficiency than previous works at the core level.
At the system level, including external DRAM access, the accelerator achieves 44.7~$\mu\mathrm{s}$/token and 5.87~$\mu\mathrm{J}$/token for a 30-s audio window, paving the way for efficient ASR on resource-constrained edge devices. 
\end{abstract}


\section{Introduction}
\label{sec:intro}
Transformer-based ASR models, such as S2T-M~\cite{S2TM}, Wav2Vec~\cite{wav2vec}, and Whisper~\cite{whisper}, provide strong recognition accuracy across diverse acoustic conditions. However, their multi-head attention (MHA) and feed-forward network (FFN) layers require substantial matrix-multiplication computation and data movement. This challenge is particularly significant for low-power edge devices, where inference latency and energy are determined not only by multiply--accumulate (MAC) operations, but also by external memory access (EMA), on-chip SRAM access, and intermediate activation transfers.

Various prior works reduce MAC operations through input-independent model-compression techniques, including structured pruning, quantization, low-rank approximation, and knowledge distillation. Structured pruning~\cite{xu2025effective} enables sparse PE arrays through block-wise or N:M sparsity, while 4-bit quantization~\cite{ding2024usm} compresses model size to 9.4\% and recovers the accuracy via quantization-aware fine-tuning. Low-rank approximation based on activation PCA~\cite{kamahori2025liteasr} further reduces encoder parameters and MAC operations through factorized linear layers. Knowledge distillation is often combined with these methods to recover accuracy under aggressive compression budgets~\cite{rathod2022multi,peng2023dphubert,yuan2023compressed}. However, such input-independent approaches often incur accuracy degradation and require fine-tuning to restore recognition performance.

On the other hand, the input-dependent approach, like token merging~\cite{tome}, reduces computation according to the redundancy of the current input sequence.
A-ToMe~\cite{atome} applies token merging to ASR by merging two tokens into one for the FFN input. However, the two-to-one merging in A-ToMe will force dissimilar tokens to be merged, leading to feature drift and thus requiring fine-tuning to recover recognition performance.
FastAST~\cite{fastast} also performs token merging for the FFN input, but it searches for the matching candidates over the entire token sequence.
The global matching in FastAST incurs substantial similarity-computation and data-access overhead.

Beyond model compression, hardware accelerators have also been developed to improve ASR efficiency.
The LSTM-based design~\cite{tambe202216} has lower computational complexity, but suffers from a relatively high word error rate (WER) on challenging large-vocabulary benchmarks such as LibriSpeech.
Recent Transformer-based designs achieve lower WERs. They improve their energy efficiency through adaptive precision~\cite{jo202523}, weight factorization and dynamic batching~\cite{moon2025t}, and context-aware redundancy skipping~\cite{ren202618}. Although their designs achieve good energy efficiency, they still consume significant area and power. For low-power ASR applications, there is still room for further optimization.

Addressing the above challenges, this paper presents a low-power ASR accelerator for the Whisper encoder, where higher arithmetic intensity occurs, co-optimized from algorithmic and architectural perspectives.
At the algorithm level, we apply Local Token Merging (LTM) only to K/V tokens (KV-LTM) instead of all Q/K/V tokens. KV-LTM reduces 43.6\% of the MAC operations in MHA while preserving full-resolution Q representations, thereby avoiding the compression of accuracy-sensitive query information and eliminating the need for unmerge steps.
For a low-power architecture, we adopt dual Matrix-Multiplication Engines (MEs) with spatial data reuse and Phase-Aware Scheduling (PAS) to maximize hardware utilization and minimize data movement. This scheduling maximizes hardware utilization by operating two MEs in parallel during the KV-LTM phase and in a pipeline during the self-attention and FFN phases. In an ME, the same weight is shared across multiple computing blocks to enable spatial data reuse.
In each computing block, the active partial-sum buffer is reduced to 512~B with the tile-based outer-product dataflow, amounting to only 8~KB across the sixteen computing blocks.
The resulting implementation achieves an inference latency of $44.7~\mu\mathrm{s}$ and an energy of $5.87~\mu\mathrm{J}$ per encoder token within a core area of 0.386 mm$^2$ and a power consumption of 60.6 mW.

The rest of the paper is organized as follows. Section~\ref{sec:algo} presents the proposed KV-LTM. Section~\ref{sec:arch} describes the hardware architecture. Section~\ref{sec:exp} shows the experimental results. Finally, Section~\ref{sec:con} concludes the paper.

\begin{figure}[!t]
    \centering
    \includegraphics[width=0.75\linewidth]{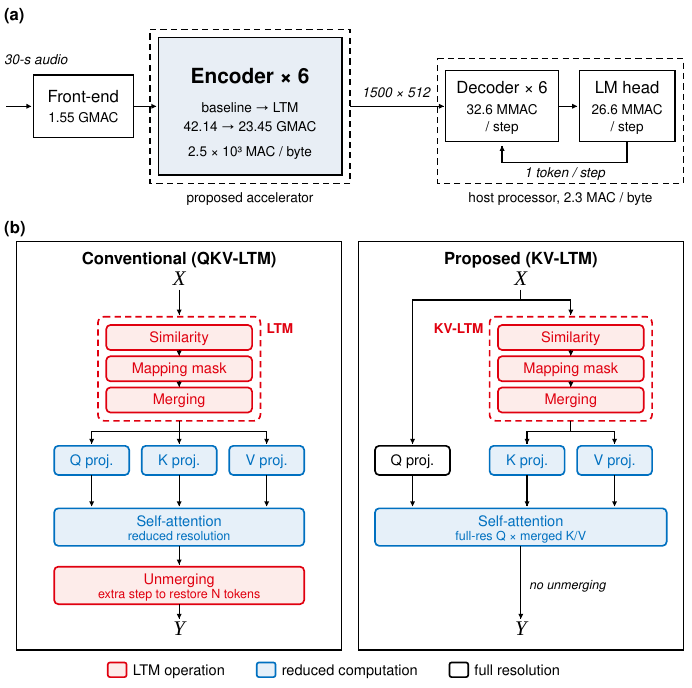}
    \caption{(a) Model overview and accelerator scope. (b) The difference between the conventional and the proposed token merging for MHA.}
    \label{fig:MHA_w_LTM}
\end{figure}

\begin{figure}[!t]
    \centering
    \includegraphics[width=0.75\linewidth]{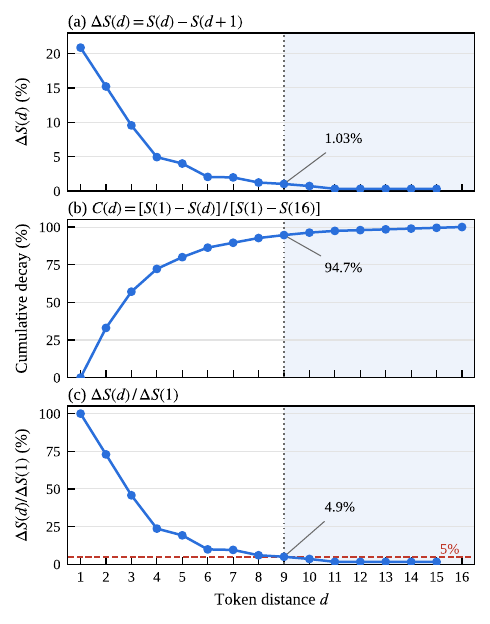}
    \caption{Decay of token similarity with token distance $d$, where $S(d)$ is the
    cosine similarity between two token embeddings $d$ tokens apart, averaged over
    encoder layers.
    (a) Similarity slope $\Delta S(d)$.
    (b) Cumulative decay $C(d)$.
    (c) Relative slope $\Delta S(d)/\Delta S(1)$.}
    \label{fig:CS_slope}
\end{figure}

\section{Local Token Merging (LTM) for K/V}
\label{sec:algo}

\subsection{Overview of Whisper and Scope of LTM}
\label{subsec:algo_scope}

Fig.~\ref{fig:MHA_w_LTM}(a) shows Whisper-Base~\cite{whisper}, the configuration targeted in this work. A 30-s audio window is converted into 1500 tokens and processed at once by the six-layer encoder, whereas the six-layer decoder generates the transcription one token at a time. Since the encoder reuses every weight across the 1500 tokens, its arithmetic intensity reaches about $2.5\times10^{3}$ MAC per byte of weight, while the decoder uses every weight only once per generated token, reaches only 2.3 MAC per byte, and remains memory-bound regardless of the dataflow. This work therefore targets the encoder part.

Since the encoder workload grows with the number of tokens and neighboring speech frames are highly redundant, we reduce this workload by exploiting this redundancy to merge similar tokens before MHA and FFN. Token merging~\cite{tome, atome, atom} includes four steps: bipartite soft matching (BSM) for token similarity calculation, mask generation, merging, and unmerging of similar tokens. In BSM, the tokens are divided into two alternating sets, in which the even-position tokens serve as sources and the odd-position tokens as targets. Each source is matched to the target with the highest cosine similarity, which forms the mapping mask, and is then averaged into that target. Since only the sources, i.e., half of the tokens, can be merged, the merging ratio is bounded by 50\%. The mapping, merging, and unmerging operations are detailed in Section~\ref{subsec:arch_tme}.

Our proposed local token merging (LTM) adopts the same steps but with two key differences: local merging instead of global merging~\cite{fastast} or single-adjacent-token merging~\cite{atome}, and applying LTM to the input of K/V (denoted as KV-LTM) instead of Q alone or Q/K/V (denoted as Q-LTM and QKV-LTM, respectively) in MHA (as shown in Fig.~\ref{fig:MHA_w_LTM}(b)) in addition to the FFN input as in~\cite{fastast, atome}. The local window reduces unnecessary matching computation. KV-LTM further reduces the computation in the attention layer with low accuracy loss. Since the FFN output is unmerged to the full resolution, the encoder output retains all 1500 tokens, so that the decoder is unchanged.

\subsection{Local Window Size}
\label{subsec:algo_window}

The reason for local token merging is the localized similarity of speech tokens, as shown in Fig.~\ref{fig:CS_slope}. The dashed line in Fig.~\ref{fig:CS_slope}(c) marks 5\%. From $d=9$ onward (dotted line, shaded region), the relative slope falls below 5\% and $C(d)$ reaches 94.7\%. The figure shows that the decay of the cosine similarity becomes saturated when the distance between two tokens reaches nine, which implies that searching beyond this distance yields diminishing returns.
On the other hand, severely limited regions (e.g., a distance of 1 as in A-ToMe~\cite{atome}) inevitably lead to feature drift caused by forced matching.
To secure adequate candidates without introducing unnecessary noise, the search window should exceed 9.
Thus, we select a hardware-friendly window size of 16 tokens (a power of two). This local window size also helps reduce the required similarity calculation complexity and buffer size.

A quantitative comparison of window sizes, including the adjacent matching of A-ToMe and the global matching of FastAST, is presented in Section~\ref{subsec:window_results}.

\subsection{LTM on K/V Inputs}
\label{subsec:algo_kv}

\begin{table}[tb]
    \caption{Performance comparison of applying LTM to the MHA input, highlighting that KV-LTM best preserves model accuracy by maintaining a full-resolution Q.}

    \resizebox{\linewidth}{!}{
    \begin{tabular}{lccc}
        \toprule
         & \textbf{Q-LTM} & \textbf{QKV-LTM} & \textbf{KV-LTM} \\
        \midrule
        Merged projection & Q & Q, K, V & K, V \\
        Computation reduction\textsuperscript{1} (\%) & 43.6 & 68.6 & 43.6 \\
        Unmerge step & yes & yes & no \\
        Q : K/V proj. ops\textsuperscript{2} & 1 : 4 & 1 : 2 & 1 : 1 \\
        WER\textsuperscript{3, 4} ($\Delta$) & 4.59 (+0.28) & 5.26 (+0.94) & \textbf{4.34 (+0.03)} \\
        \bottomrule
    \end{tabular}
    }
    \label{tab:QKV_pref}

\vspace{0.5ex}
\scriptsize
\textsuperscript{1} Reduction of the MAC operations in the MHA, including the Q/K/V projections, $QK^\mathrm{T}$, $PV$, and the output projection.

\textsuperscript{2} Ratio of the MAC operations of the Q projection to those of the K and V projections, which are executed on the two parallel engines.

\textsuperscript{3} All metrics are evaluated on the test-clean subset of the LibriSpeech dataset \cite{panayotov2015librispeech}. All configurations also apply LTM to the FFN input.

\textsuperscript{4} Values in parentheses represent the degradation relative to the WER of the quantized baseline without LTM (4.31\%; 4.28\% at full precision under the same evaluation setup), computed before rounding.

\end{table}

In addition to the localized search window, the second key difference is how to apply LTM to the MHA input. As shown on the left of Fig.~\ref{fig:MHA_w_LTM}(b), the conventional approach applies token merging to all inputs of MHA, which implies that all Q/K/V inputs are merged. However, the model is more sensitive when merging the Q input, as depicted in Table~\ref{tab:QKV_pref}. Specifically, with the same 43.6\% reduction of the MHA computation, merging Q alone degrades the WER by 0.28\%, about ten times that of KV-LTM (0.03\%). Furthermore, the conventional QKV-LTM achieves the largest computation reduction of 68.6\%, but its WER degradation of 0.94\% is no longer negligible.
Thus, token merging is exclusively applied to the K/V inputs instead of the Q/K/V inputs.

With a 50\% merging ratio, the combined operation count of the merged K and V generations is the same as that of the Q generation. In Q-LTM, by contrast, the Q projection processes only the merged tokens while the K and V projections process all tokens, so the two paths differ by a factor of four in operation count (Table~\ref{tab:QKV_pref}) and cannot be balanced on two parallel engines.
This balance in KV-LTM allows two parallel computing paths, as shown in Fig.~\ref{fig:MHA_w_LTM}(b), since the operation count of the similarity computation is negligible, less than 0.2\% of the MHA computation. This also enables input data reuse and higher hardware utilization, as detailed in Section~\ref{sec:arch}.

Moreover, this approach brings an extra hardware benefit: Zero-Overhead MHA Resolution Recovery. Because Q remains at full resolution, the attention computed between the full-resolution Q and the reduced-resolution K/V is inherently at full resolution. This implies that no unmerging step is required, unlike Q-LTM and the conventional QKV-LTM shown in Fig.~\ref{fig:MHA_w_LTM}(b), thus achieving zero-overhead MHA resolution recovery. In Q-LTM and QKV-LTM, the MHA output contains only the merged tokens, so unmerging copies each merged output back to its source positions before the residual connection and the following layer. Although this involves no MAC operations, it requires the eight Token Mapping Engines (TMEs) to process all 94 windows of 512 channels, i.e., up to 6,144 cycles per encoder layer, which KV-LTM avoids entirely. Note that LTM on the FFN still utilizes all four steps.

\section{Proposed Hardware Architecture}
\label{sec:arch}

\begin{table}[!t]
\centering
\caption{MAC breakdown of the Whisper-Base encoder per 30-s audio input in INT8$\times$INT4-equivalent MACs.}
\label{tab:mac_breakdown}

\footnotesize
\setlength{\tabcolsep}{4pt}
\begin{tabular}{|l|*{2}{>{\raggedleft\arraybackslash}p{38pt}|>{\raggedleft\arraybackslash}p{16pt}|}c|}
\hline
\rowcolor{gray!20} & \multicolumn{2}{c|}{Baseline} & \multicolumn{2}{c|}{+LTM} & Reduction \\
\rowcolor{gray!20} \multirow{-2}{*}{Operation} & \multicolumn{1}{c|}{GMAC(A)} & \multicolumn{1}{c|}{\%} & \multicolumn{1}{c|}{GMAC(B)} & \multicolumn{1}{c|}{\%} & (A/B) \\ \hline
Q/K/V proj. & 7.08 & & 4.72 & & 1.5$\times$ \\ \cline{1-2}\cline{4-4}\cline{6-6}
QK$^\mathrm{T}$, PV\textsuperscript{1} & 27.65 & & 13.82 & & 2.0$\times$ \\ \cline{1-2}\cline{4-4}\cline{6-6}
O proj. & 2.36 & \multirow{-3}{*}{66.3} & 2.36 & \multirow{-3}{*}{68.7} & 1.0$\times$ \\ \hline
FFN$_1$, FFN$_2$ & 18.87 & 33.7 & 9.44 & 31.0 & 2.0$\times$ \\ \hline
Similarity\textsuperscript{1,2} & -- & -- & 0.07 & 0.2 & -- \\ \hline
\rowcolor{gray!20} Encoder total & 55.96 & 100 & 30.41 & 100 & 1.84$\times$ \\ \hline
\end{tabular}

\vspace{0.5ex}
\begin{minipage}{\columnwidth}
\scriptsize
\textsuperscript{1} INT8$\times$INT8 operations, which are executed twice on the INT8$\times$INT4 MAC array and are thus counted as two MACs.\par
\textsuperscript{2} For both KV-LTM and LTM on the FFN.\par
\end{minipage}
\end{table}

\subsection{Design Analysis}
\label{subsec:arch_ana}
\subsubsection{Computation Breakdown} The breakdown of the required MAC counts is listed in Table~\ref{tab:mac_breakdown}, where the INT8$\times$INT8 operations are counted as two MACs, since they are executed twice on the INT8$\times$INT4 MAC array. MHA accounts for 66.3\% of the baseline computation. With the proposed LTM algorithm applied, the improved model requires 30.41~GMAC per inference, a $1.84\times$ reduction from the baseline.

\subsubsection{Throughput Requirement} Considering a 100-ms response-latency target for interactive ASR, i.e., the portion of the 200-ms conversational turn-taking gap~\cite{stivers2009turn} that is commonly allocated to the acoustic front-end, the required effective throughput is 304.1~GMAC/s. Therefore, the proposed accelerator targets a peak throughput of 512~GMAC/s to provide a sufficient throughput margin. At the target frequency of 1~GHz, the proposed accelerator adopts 512 MAC units, corresponding to 1.024~TOPS for INT8$\times$INT4 operations when one MAC is counted as two operations.

\subsection{Design Concept}
\label{subsec:arch_concept}
\begin{figure}[t]
    \centering
    \includegraphics[width=\linewidth]{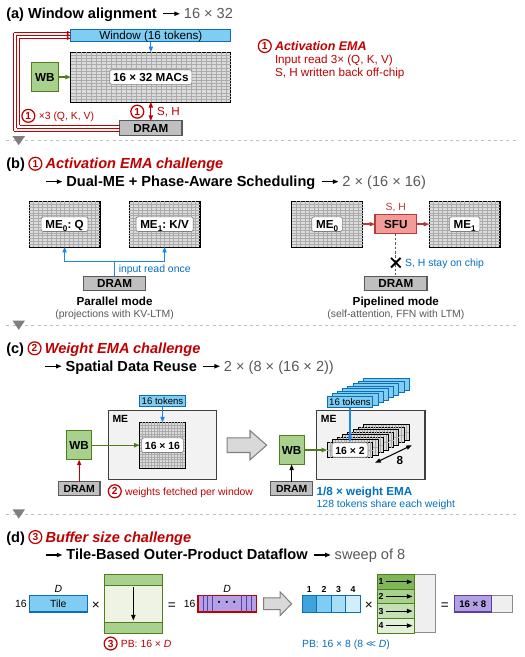}
    \caption{Derivation of the MAC-array organization: (a) a $16\times32$ array, (b) Dual-ME with phase-aware scheduling, (c) spatial data reuse, and (d) tile-based outer-product dataflow. S and H denote the attention scores and the FFN hidden activations, respectively. WB and PB denote the weight and partial-sum buffers, respectively.}
    \label{fig:concept}
\end{figure}

Based on the above analysis, the next question is how to design a low-power and low-cost ASR accelerator. For accelerators, on-chip memory usually dominates the chip area, e.g., 78.39\% of the area even in the proposed design (Section~\ref{subsec:perf_breakdown}). Thus, we target a small on-chip memory to reduce cost. However, a small on-chip memory cannot hold the activations and weights of a layer, which increases EMA and internal SRAM access, and thus the total system-level energy consumption, making EMA one of the main challenges.

To solve the above dilemma between buffer size and memory access, Fig.~\ref{fig:concept} shows our architecture derivation. First, Fig.~\ref{fig:concept}(a) shows the naive mapping of the 512 MACs to a $16\times32$ MAC array aligned with one 16-token LTM window (\textit{window alignment}). This mapping faces an \textit{activation EMA challenge}. The input of a layer is read three times, once for each of the Q, K, and V projections, and the attention scores S and the FFN hidden activations H are written to off-chip memory and read back between the operations producing and consuming them. To solve this, we propose \textbf{Dual-ME} in Fig.~\ref{fig:concept}(b), which exploits the parallel datapaths enabled by KV-LTM and divides the $16\times32$ MAC array into two MEs. Furthermore, we propose \textbf{phase-aware scheduling} in Fig.~\ref{fig:concept}(b) to schedule the two MEs in parallel to share the same input in the projection with KV-LTM phase, and in a pipeline to forward intermediate data directly between the MEs in the self-attention and FFN-with-LTM phases. The parallel mode enables the input to be read only once, and the pipelined mode avoids EMA for the intermediate data.

Second, although the Dual-ME organization reduces activation EMA, it still faces a \textit{weight EMA challenge}. Since each weight buffer holds only a slice of a weight matrix, the weights are re-fetched from off-chip memory for every 16-token window. To solve this, we adopt \textbf{spatial data reuse}, which divides each ME into eight $16\times2$ computing blocks, each still aligned with a different 16-token window (Fig.~\ref{fig:concept}(c)). Thus, the same weight is shared by 128 tokens.

Third, this organization faces a \textit{buffer size challenge} in reusing each input tile across the weights. Each block keeps the partial sums of a full weight sweep, and thus the partial-sum buffer size is multiplied by the number of blocks. To reduce the buffer size, we propose the \textbf{tile-based outer-product dataflow} to limit the weight sweep of each block to eight tiles, while each input tile is still reused for eight cycles (Fig.~\ref{fig:concept}(d)).

\begin{figure*}[!t]
    \centering
    \includegraphics[width=1\linewidth]{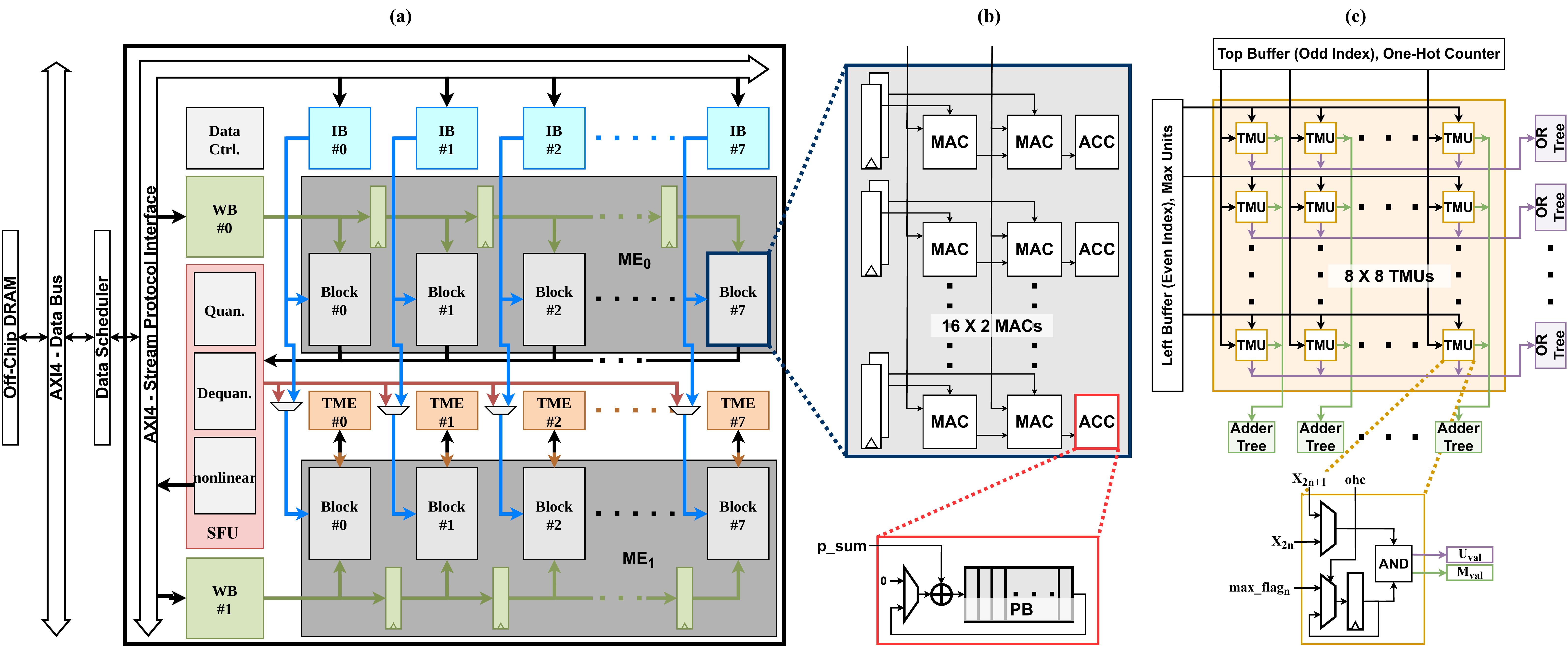}
    \caption{Overall architecture of the proposed accelerator.
            (a) Top-level organization,
            (b) internal organization of a computing block, and
            (c) TME organization with an $8 \times 8$ TMU array.}
    \label{fig:overall}
\end{figure*}

\subsection{Overall Architecture}
\label{subsec:arch_all}
Fig.~\ref{fig:overall} illustrates the overall architecture supporting phase-aware scheduling. This design consists of two MEs for matrix multiplication, eight TMEs for data mapping, a special function unit (SFU) for nonlinear operations and quantization/dequantization units, and SRAM buffers.
The on-chip storage includes a 64-KB input buffer (IB), two 16-KB weight buffers (WBs), and 8~KB of distributed partial-sum buffers (PBs), for a total of 104~KB.
The input buffer is divided into eight 8-KB banks to provide parallel activation bandwidth and multicast delivery to the corresponding computing blocks in the two MEs, while WB$_0$ and WB$_1$ supply weight tiles to the upper and lower MEs, respectively.

The selected 512-MAC compute fabric is partitioned into the two MEs, each containing eight parallel computing blocks of $16 \times 2$ MACs, as derived in Fig.~\ref{fig:concept}. Each computing block operates on a 16-token input tile, thereby matching the local-window granularity of the TMEs. The detailed computing-block micro-architecture is described in Section~\ref{subsec:arch_me}.

\subsection{Phase-Aware Scheduling}
\label{subsec:arch_sched}

\begin{figure*}[htbp]
    \centering
    \includegraphics[width=1.0\linewidth]{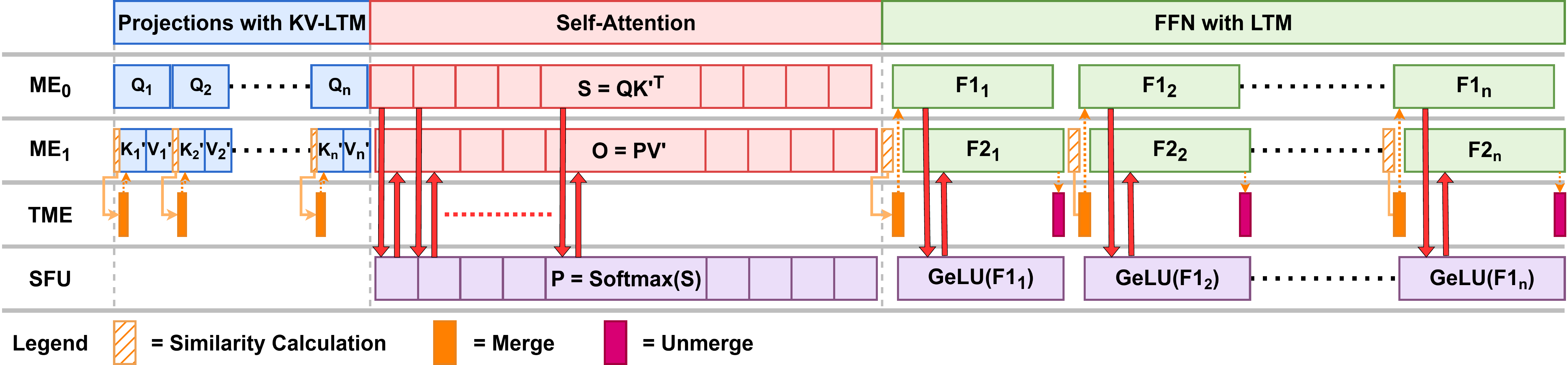}
    \caption{Phase-aware scheduling of the main components in the proposed accelerator.}
    \label{fig:sched}
\end{figure*}

Fig.~\ref{fig:sched} depicts the phase-aware scheduling. The execution is divided into three phases: Projection with KV-LTM, Self-Attention, and FFN-with-LTM. In the projection with KV-LTM phase, the two MEs are operated independently, one for the Q projection and the other for K/V generation with LTM. In the self-attention phase, the two MEs are operated in a pipeline, one for $QK^\mathrm{T}$, with the resulting S fed to the other for $PV$. The FFN-with-LTM phase also uses a pipelined configuration, where one is for FFN$_1$ and the other is for LTM and FFN$_2$.

The details of each phase are as follows. For the projection with KV-LTM phase, Input Bank$_n$ multicasts the activation tile to Block$_n$ in both MEs through the blue paths. In ME$_0$, weight tiles from WB$_0$ are propagated through the computing blocks to perform the full-resolution Q projection. Meanwhile, ME$_1$ computes local similarity scores for the input sequence and sends them to the corresponding TME through the orange paths for data merging. Each TME generates a mapping mask and merges tokens within its local window. Once merging is completed, the merged tokens are returned to the corresponding computing block in ME$_1$. WB$_1$ then sequentially supplies the K and V weight tiles for ME$_1$ to perform K/V projections on the merged-token sequence.

In the self-attention phase, the two MEs are reconfigured as an attention pipeline. ME$_0$ performs tile-level computation using full-resolution Q and merged-token K. The resulting score tiles are then sent to the SFU for exponentiation and forwarded to ME$_1$ through the red path. The lower ME multiplies the SFU outputs by the corresponding V tiles. Their partial outputs are accumulated in the spare space of the input banks without external memory access. This inter-engine forwarding keeps the attention intermediates on chip and avoids writing them to off-chip memory.  The softmax computation follows~\cite{dao2024flashattention2, stevens2021softermax}.

For FFN-with-LTM, the execution includes token merging, reduced-token FFN computation, and token unmerging.
First, the computing blocks in ME$_1$ compute similarity scores within their assigned windows and forward the results to the corresponding TMEs. This procedure follows the same similarity-to-mapping flow as KV-LTM. However, unlike KV-LTM, each TME retains the generated mapping mask until the FFN computation is completed. The retained mask is required to restore the FFN output to the original token resolution during unmerging.

After token merging, ME$_0$ performs FFN$_1$ using weight tiles from WB$_0$. The resulting activations are sent to the SFU for nonlinear processing, and the SFU outputs are forwarded to ME$_1$ through the red path. ME$_1$ then performs FFN$_2$ using weight tiles from WB$_1$. The reduced-token FFN output is subsequently sent to the corresponding TME, which applies the retained mapping mask to unmerge the output and restore the full-resolution token sequence. The restored output is then forwarded to the next Transformer layer.

\subsection{Matrix Multiplication Engine}
\label{subsec:arch_me}

\begin{figure}[ht]
    \centering
    \includegraphics[width=1\linewidth]{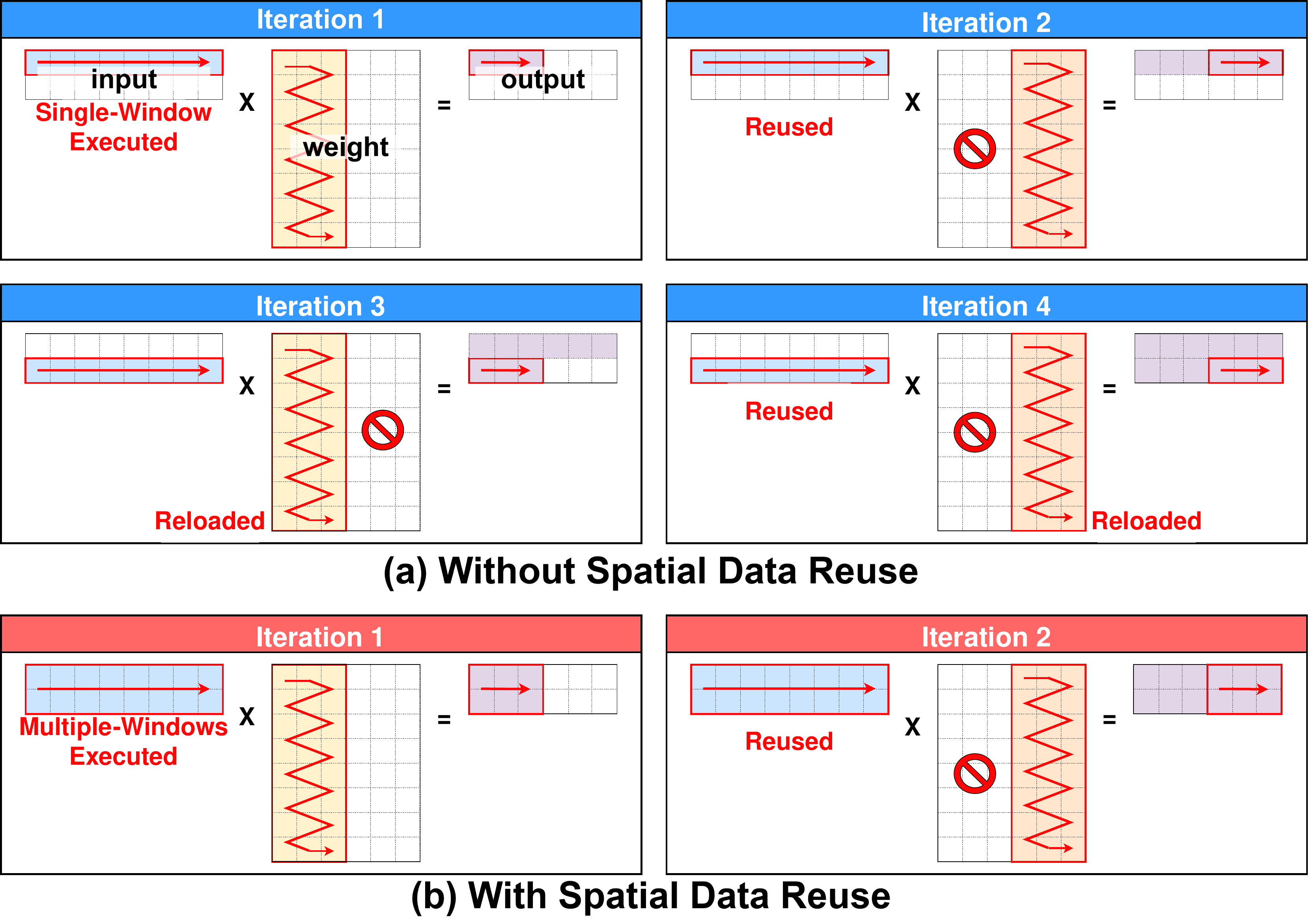}
    \caption{Illustration of spatial data reuse across the computing blocks.}
    \label{fig:sr}
\end{figure}

Fig.~\ref{fig:overall}(a) illustrates the ME architecture with eight computing blocks and $16\times2$ MACs in each block. The reason for using $16\times2$ MACs in each block is to fit the local 16-token window height for the proposed LTM and thus avoid unnecessary cross-block data transfer.

Based on this window-aligned organization, different computing blocks operate on independent 16-token input windows.
However, as shown in Fig.~\ref{fig:concept}(c), these eight blocks share the same weight to reduce EMA. The required EMA for weight is illustrated in Fig.~\ref{fig:sr} with a simplified matrix multiplication example. In Fig.~\ref{fig:sr}(a), a typical tile-based computation will take the first row of input and multiply it with the first columns of weight at the first iteration. At the second iteration, the operation proceeds to the second columns of weight and discards the first columns of weight due to the buffer size constraint. Thus, at the third iteration, the first columns of weight will need to be reloaded for the second row of input. To avoid such reloading, we can process the two rows at the same time and share the columns of weight with the Spatial Data Reuse (SDR), as shown in Fig.~\ref{fig:sr}(b). In this design, with eight parallel blocks, the required EMA is reduced by 8$\times$ for weight loading.
Furthermore, rather than broadcasting the weight tile to all blocks simultaneously, the weight tile is propagated through the computing blocks in a pipelined manner.
This avoids routing problems during the layout. In addition, the results are output one by one, which enables a single SFU instead of parallel SFUs for processing.

\begin{figure}[t]
    \centering
    \includegraphics[width=1\linewidth]{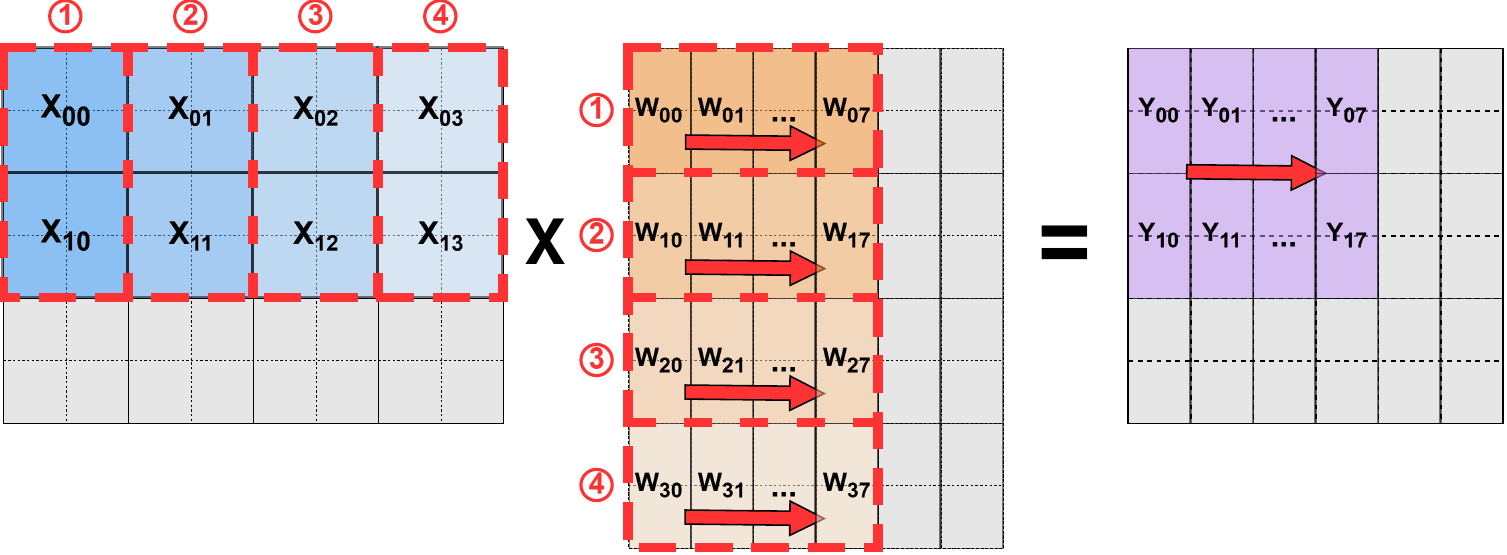}
    \caption{Tile-based outer-product dataflow.}
    \label{fig:flow}
\end{figure}

Fig.~\ref{fig:overall}(b) shows the circuits of the computing block with its schedule shown in Fig.~\ref{fig:flow}. In this schedule, the 16-token input is reused for eight successive weight tiles (corresponding to eight weight pipeline stages), reducing repeated accesses to the input buffer during local matrix multiplication.

Within each ME, the computing block adopts the Tile-Based Outer-Product Dataflow (TOD) shown in Fig.~\ref{fig:flow} to reduce the active partial-sum footprint. For a typical input-stationary matrix multiplication, a fixed input tile is multiplied with the whole weight matrix and generates a large number of partial sums, which requires a large partial-sum buffer. In particular, when the weight sweep spans the full hidden dimension $D$, partial sums associated with all output positions in the sweep range must remain active simultaneously.

To avoid this overhead, the proposed dataflow restricts the weight sweep range to a fixed group of eight weight tiles. As illustrated in Fig.~\ref{fig:flow}, the input and weight tiles have sizes of $16\times2$ and $2\times1$, respectively, and each tile multiplication generates a $16\times1$ partial-sum fragment. Instead of sweeping across the full hidden dimension, the computing block locally sweeps over only eight adjacent weight tiles at a time.
Therefore, only eight partial-sum fragments need to remain active in the PB, reducing the required active PB depth from $D$ to $8$. Since each fragment holds sixteen 32-bit partial sums, the partial-sum buffer of a computing block requires only 512~B.

The upper part of Fig.~\ref{fig:flow} illustrates the traversal within one weight-column group. First, the computing block processes $X_{00}$ with the local weight range from $W_{00}$ to $W_{07}$. The input tile then shifts horizontally to $X_{01}$, while the corresponding weight sweep region moves downward to $W_{10}$--$W_{17}$. The same procedure is repeated for $X_{02}$ with $W_{20}$--$W_{27}$ and for $X_{03}$ with $W_{30}$--$W_{37}$. During this traversal, the partial results are accumulated into the active partial-sum footprint associated with the current eight-column weight group. The same procedure is then repeated for the next weight-column group, and the data movement of the input rows and weight columns is depicted in Fig.~\ref{fig:sr}.
\subsection{Token Mapping Engine}
\label{subsec:arch_tme}

While the MEs execute matrix multiplication, the TMEs perform the localized mapping operations required by LTM. The proposed accelerator contains eight TMEs, where TME$_n$ is associated with computing block$_n$ and Input Bank$_n$. Each TME processes one local 16-token group, which is divided into eight source tokens and eight target tokens. As shown in Fig.~\ref{fig:overall}(c), each TME consists of an $8 \times 8$ array of token merging units (TMUs). Each TMU stores one binary mapping bit between a source-token position and a target-token position.

The TMU array is reused in three TME operating modes: \textit{check}, \textit{merge}, and \textit{unmerge}. The \textit{check} mode generates and stores the binary mapping mask~$\mathbf{M}$, the \textit{merge} mode applies the stored mapping to reduce the token sequence, and the \textit{unmerge} mode restores the full token resolution after reduced-token FFN execution. By reusing the same TMU array across these modes, the TME avoids a centralized mapping buffer and explicit data permutation. The details are shown below.

\subsubsection{Check Mode} For the binary mapping mask $\mathbf{M}$,
\begin{equation}
M_{i,j}
=
\begin{cases}
1, & j = \displaystyle\arg\max_{k} \mathrm{sim}_{i,k}, \\
0, & \text{otherwise},
\end{cases}
\label{eq:tme_mapping}
\end{equation}
where $\mathrm{sim}_{i,k}$ denotes the similarity score between source token $i$ and target token $k$. Therefore, each source row in $\mathbf{M}$ is one-hot encoded.

The TME performs row-maximum tracking while the similarity scores are streamed into the array. After the maximum score of a source row is determined, the corresponding TMU stores the one-hot mapping bit locally. As a result, the TME retains only the binary mapping mask and does not require a separate buffer for the complete similarity matrix.

\subsubsection{Merge Mode} The merged value is

\begin{equation}
\mathbf{X}_{\mathrm{merge}}
=
\left(\mathbf{I}+\mathrm{diag}(\mathbf{M}^{T}\mathbf{1})\right)^{-1}
\left(\mathbf{X}_{\mathrm{target}}
+
\mathbf{M}^{T}\mathbf{X}_{\mathrm{source}}\right),
\label{eq:tme_merge}
\end{equation}
where $\mathbf{1}$ denotes an all-ones vector, so that each target token is averaged with the source tokens mapped to it.

The merged values are accumulated along the vertical direction and collected at the bottom of the TMU array. This orthogonal dataflow performs the equivalent operation of $\mathbf{M}^{T}\mathbf{X}_{\mathrm{source}}$ without explicitly materializing or transferring $\mathbf{M}^{T}$. The merged tokens are then returned to the associated lower-ME computing block for the reduced-token K/V projection or FFN computation.

\subsubsection{Unmerge Mode} The unmerged output is

\begin{equation}
\mathbf{X}_{\mathrm{source}}^{\mathrm{out}}
=
\mathbf{M}
\mathbf{X}_{\mathrm{merge}}^{\mathrm{out}}.
\label{eq:tme_unmerge}
\end{equation}

The routed values are collected along the row direction at the TME output boundary. Since every source row in $\mathbf{M}$ contains only one active mapping bit, each source-token position selects exactly one reduced-token output. Therefore, the unmerge operation does not require arbitration or complex conflict handling. The restored source-token outputs are combined with the retained target-token outputs to reconstruct the full-resolution sequence for the residual connection and the following Transformer layer.

By reusing the same $8 \times 8$ TMU array across the three operating modes, each TME performs local mapping, token merging, and token restoration with limited storage and control overhead. The eight TMEs operate in parallel with the eight computing-block lanes, allowing LTM to be integrated with the ME dataflow without introducing a large centralized similarity or mapping buffer.

\section{Experimental Results}
\label{sec:exp}

\subsection{Experimental Setup}
\begin{figure}[htbp]
    \centering
    \includegraphics[width=0.5\linewidth]{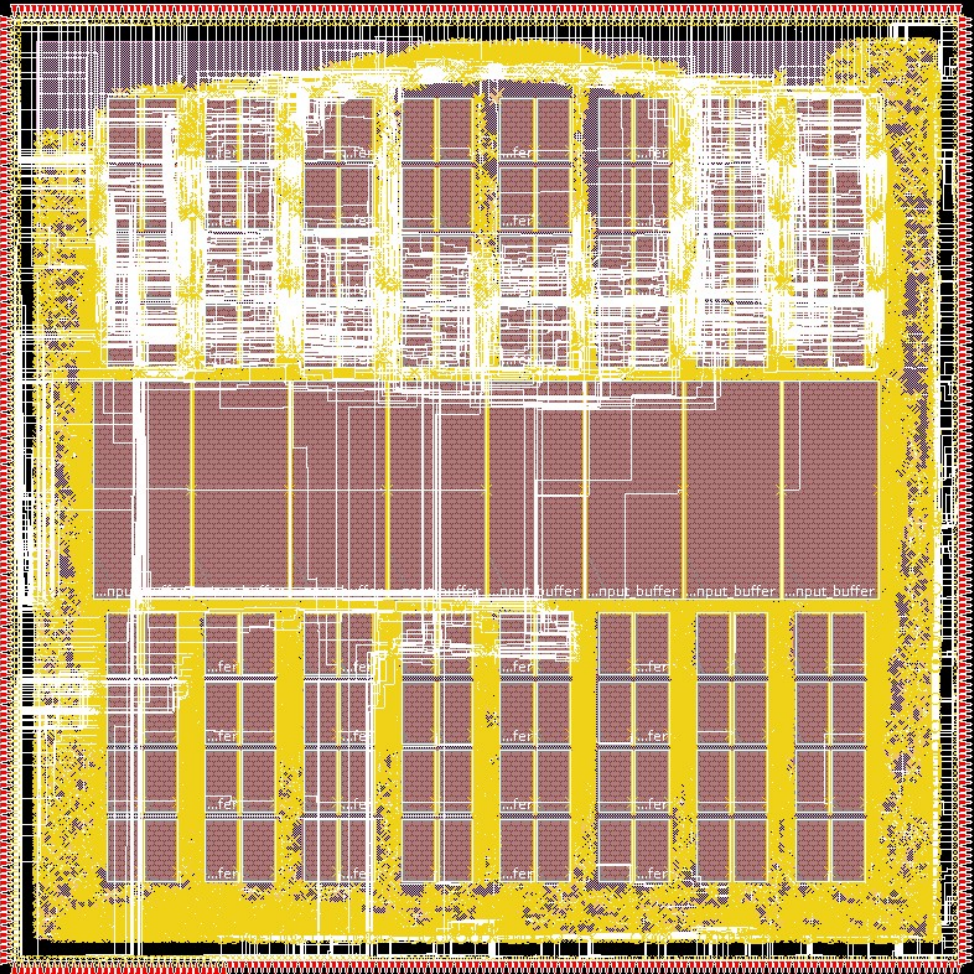}
    \caption{Physical layout of the proposed accelerator in TSMC 16nm technology. The core occupies 0.386 mm$^2$ and operates at 1 GHz.}
    \label{fig:APR_and_specs}
\end{figure}

To evaluate the algorithm performance, we integrate KV-LTM and LTM into the pre-trained ASR model Whisper-Base~\cite{whisper}. All evaluations are conducted on the LibriSpeech dataset~\cite{panayotov2015librispeech}, and the pre-trained model is quantized using the HQQ method~\cite{hqq} for hardware implementation.

For hardware validation, the proposed architecture is implemented using a standard cell-based design flow, including synthesis and place-and-route, in TSMC 16nm FinFET technology. Fig.~\ref{fig:APR_and_specs} shows the physical layout. All reported power and area numbers are obtained from post-layout simulations.

\subsection{Performance Breakdown}
\label{subsec:perf_breakdown}
\begin{figure}[t]
    \centering
    \includegraphics[width=\linewidth]{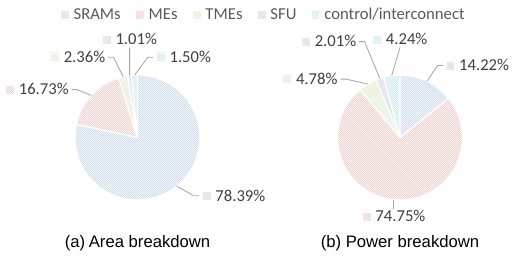}
    \caption{(a) SRAMs dominate area (78.39\%). (b) The main computing units, MEs, dominate power (74.75\%).}
    \label{fig:area_power}
\end{figure}
\subsubsection{Area Breakdown}
As shown in Fig.~\ref{fig:area_power}(a), the SRAM buffers dominate the area (78.39\%), while the overhead from the proposed algorithmic optimization and scheduling, i.e., KV-LTM/LTM and the interconnect for phase-aware scheduling, occupies only 3.86\% combined, proving that these optimizations are cost-effective.

\subsubsection{Power Breakdown}
Unlike the area breakdown, the MEs dominate the power in Fig.~\ref{fig:area_power}(b), indicating that spatial data reuse and tile-based outer-product dataflow minimize on-chip buffer accesses and that phase-aware scheduling keeps the MEs highly utilized. The compact overhead consumes little power.

\begin{table}[t]
\centering
\caption{EMA of one encoder layer in the proposed design. Values are in MB.}
\label{tab:ema_bd}

\footnotesize
\begin{tabular}{|l|r|r|r|r|}
\hline
\rowcolor{gray!20} Operation & Activation & Weight / KV & Output & Total \\ \hline
Q proj. & 0.768 & 1.540 & 0.768 & 3.076 \\ \hline
K proj. & 0 & 0.770 & 0.384 & 1.154 \\ \hline
V proj. & 0 & 0.770 & 0.384 & 1.154 \\ \hline
QK$^\mathrm{T}$ & 0.768 & 4.512 & 0 & 5.280 \\ \hline
PV & 0 & 4.512 & 0.768 & 5.280 \\ \hline
O proj. & 0.768 & 1.540 & 0.768 & 3.076 \\ \hline
FFN$_1$ & 0.768 & 3.080 & 0 & 3.848 \\ \hline
FFN$_2$ & 0 & 3.080 & 0.768 & 3.848 \\ \hline
\rowcolor{gray!20} Per layer & 3.072 & 19.805 & 3.840 & 26.717 \\ \hline
\end{tabular}

\end{table}

\begin{table*}[!t]
\centering
\caption{Comparisons with state-of-the-art speech processing accelerators.}
\label{tab:CT_HW}
\small
\renewcommand{\arraystretch}{1.25}
\renewcommand{\tabularxcolumn}[1]{m{#1}}
\setlength{\tabcolsep}{3pt}
\begin{tabularx}{\textwidth}{|c|>{\centering\arraybackslash}X|>{\centering\arraybackslash}X|>{\centering\arraybackslash}X|>{\centering\arraybackslash}X|>{\centering\arraybackslash}X|}
\hline
\rowcolor{gray!20} & \textbf{JSSC"22 \cite{tambe202216}} \textsuperscript{3} & \textbf{ISSCC"26 \cite{ren202618}} \textsuperscript{3} & \textbf{ISSCC"25 \cite{jo202523}} & \textbf{ISSCC"25 \cite{moon2025t}} & \textbf{This Work} \\ \hline
\cellcolor{gray!20} Implementation & Chip & Chip & Chip & Chip & \textbf{Post-Layout Simulation} \\ \hline
\rowcolor{gray!20} \multicolumn{6}{|c|}{\textbf{Architecture Metrics}} \\ \hline
\cellcolor{gray!20} Technology [nm] & 16 & 22 & 28 & 16 & \textbf{16} \\ \hline
\cellcolor{gray!20} Supply Voltage\textsuperscript{1} [V] & 1 & 1 & 1.1 & 0.85 & \textbf{0.8} \\ \hline
\cellcolor{gray!20} Max Frequency [MHz] & 573 & 582 & 200 & 450 & \textbf{1000} \\ \hline
\cellcolor{gray!20} Power\textsuperscript{1} [mW] & 450 & 673 & 559.2 & 152.5 & \textbf{60.6} \\ \hline
\cellcolor{gray!20} Area (Core / Chip) [mm$^2$] & 8.84 / 25 & - / 5.33 & - / 20.25 & - / 10.15 & \textbf{0.386 / -} \\ \hline
\cellcolor{gray!20} Precision (A/W) & FP8/FP8 & MXFP8/MXFP8 & INT2-8/INT8 & INT8/INT8 & \textbf{ INT8/INT4\textsuperscript{6}} \\ \hline
\cellcolor{gray!20} On-Chip Memory [KB] & 5030 & 735.5 & 834 & 1320 & \textbf{104} \\ \hline
\rowcolor{gray!20} \multicolumn{6}{|c|}{\textbf{EMA-excluded On-Chip-Level Comparison}} \\ \hline
\cellcolor{gray!20} Peak Performance\textsuperscript{1} [TOPS] & 1.17 & 2.38 & 1.64 & 2.15 & \textbf{1.024} \textsuperscript{6} \\ \hline
\cellcolor{gray!20} Energy Efficiency\textsuperscript{1} [TOPS/W] & 2.6 & 3.54 & 2.93 & 14.1 & \textbf{16.9} \textsuperscript{6} \\ \hline
\cellcolor{gray!20} Area Efficiency (Core / Chip)\textsuperscript{1} [TOPS/mm$^2$] & 0.132 / 0.047 & - / 0.447 & - / 0.081 & - / 0.212 & \textbf{2.653 / -} \textsuperscript{6} \\ \hline
\rowcolor{gray!20} \multicolumn{6}{|c|}{\textbf{EMA-included System-Level Comparison}} \\ \hline
\cellcolor{gray!20} Benchmark Latency\textsuperscript{1} [$\mu$s/token] & - & - & 293.48\textsuperscript{2} & 233 & \textbf{27.2\textsuperscript{2, 7}} \\ \hline
\cellcolor{gray!20} Benchmark Energy\textsuperscript{1} [$\mu$J/token] & - & - & 14.73\textsuperscript{2} & 5.1 \textsuperscript{4}  & \textbf{4.74\textsuperscript{2, 7}} \\ \hline
\rowcolor{gray!20} \multicolumn{6}{|c|}{\textbf{Algorithm Metrics}} \\ \hline
\cellcolor{gray!20} Model & RNN & Transformer-T & Conformer & S2T-M & \textbf{Whisper-B} \\ \hline
\cellcolor{gray!20}Parameter [MB] & 3.5 & 17.43 & 10.1 & 71.1 & \textbf{37} \\ \hline
\cellcolor{gray!20}WER\textsuperscript{5}($\%$) & 10.5 & 2.98 (+0.08) & 2.8 (+0.1) & 3.5 (+0.6) & \textbf{4.34 (+0.03)\textsuperscript{8}} \\ \hline
\end{tabularx}
\vspace{0.25ex}
\normalsize

\vspace{0.5ex}
\begin{minipage}{\textwidth}
\scriptsize
\textsuperscript{1} Reported at the highest operating frequency of each design and the associated voltage. The energy efficiency is the peak performance divided by the power at this operating point.
\textsuperscript{2} Metrics reflect encoder inference normalized per encoder input token.
\textsuperscript{3} Because these two speech processing accelerators are designed for streaming tasks, they utilize different metrics to evaluate system-level performance.
\textsuperscript{4} The benchmark energy at the maximum-frequency operating point is estimated by assuming that 75\% of the reported energy is attributed to on-chip computation. The on-chip energy is scaled according to the power-per-frequency ratio, while the external-memory energy is assumed to remain unchanged.
\textsuperscript{5} All speech-to-text workloads are evaluated on the LibriSpeech dataset.
\textsuperscript{6} The peak performance is reported with INT8 activations and INT4 weights.
\textsuperscript{7} For a 128-token input, as assumed in~\cite{moon2025t}.
\textsuperscript{8} For a 30-s window of 1500 tokens.
\end{minipage}

\end{table*}

\subsubsection{EMA Analysis}
In this analysis, we assume that the EMA energy and latency are estimated using an access energy of 3.7~pJ/bit and a bandwidth of 6.4~GB/s of LPDDR3 SDRAM~\cite{bae2012lpddr3}. For the EMA latency, since the per-layer transfer time of 4.17~ms is shorter than the per-layer computation time of 10.48~ms, EMA is hidden behind computation except in the first layer, yielding 67.1~ms per 30-s window. For the EMA energy, EMA nevertheless accounts for 4.75~mJ, or 54\% of the 8.81~mJ (core+EMA) per window, mainly due to the traffic re-streaming as shown below.

Table~\ref{tab:ema_bd} breaks down the EMA of one encoder layer by operation. The zero entries mark operands that never leave the chip owing to the input multicast of KV-LTM and the inter-ME forwarding of phase-aware scheduling, and the LTM similarity incurs no EMA, since its inputs are already on chip.
The remaining traffic is dominated by re-streaming. Because each 16-KB weight buffer holds only a slice of a weight matrix, the weights are streamed repeatedly, which spatial data reuse limits to $6.85\times$ the 1.57-MB layer weights. This residual re-streaming is the price of the compact on-chip memory.

\subsection{Hardware Comparison}
\label{subsec:result_hw}
Table~\ref{tab:CT_HW} compares the proposed design with recent state-of-the-art designs~\cite{tambe202216, ren202618, jo202523, moon2025t}. Note that we do not scale the performance due to the significant difference between the 16nm FinFET process and the planar processes of~\cite{ren202618, jo202523}. As shown in the table, our design has the best energy efficiency (EE) and a high core-level area efficiency (AE), achieving
16.90 TOPS/W and 2.653 TOPS/mm$^2$, respectively. Since~\cite{ren202618, jo202523, moon2025t} report only chip-level areas, their AEs are calculated with the chip areas and are listed for reference only.  This high AE is primarily driven by our compact core area of only 0.386 mm$^2$, representing a $22.9\times$ reduction over the core area of~\cite{tambe202216}. Such an area reduction is realized by aggressively minimizing both the on-chip buffer size to just 104 KB (at least $7\times$ smaller than prior works) and the required number of MACs by KV-LTM. These two also contribute to the power reduction.  As a result, the peak power consumption is suppressed to only 60.6 mW, which is $2.5\times$ lower than the most power-efficient one~\cite{moon2025t}. Overall, the proposed accelerator achieves a favorable tradeoff between AE and EE. In practice, however, this tradeoff is difficult to optimize, since improving EE often requires more compute resources, which tends to increase area cost and thus reduce AE.
The proposed accelerator attains both high EE and high AE.
This advantage is enabled by spatial data reuse and the tile-based outer-product dataflow, which reduce on-chip data-movement power, as well as by phase-aware scheduling, which improves resource sharing and hardware utilization to reduce area overhead.

Beyond the above core comparison, we also compare the system-level performance with EMA included in the table. Our design executes the Whisper-Base encoder with a latency of 44.7~$\mu$s/token and an energy consumption of 5.87~$\mu$J/token for the LibriSpeech dataset. For the hardware benchmark setting of a 128-token input, as assumed in~\cite{moon2025t}, the latency and energy become 27.2~$\mu$s/token and 4.74~$\mu$J/token. Compared to~\cite{moon2025t}, this translates to an $8.6\times$ lower latency per token and $1.08\times$ lower energy per token. This is due to our optimized dataflow, which results in low EMA and high hardware utilization. As a result, a complete encoder inference over a 30-s window on the proposed accelerator requires a total latency of only 67.1~ms and consumes merely 8.81~mJ of energy, while yielding a WER of 4.34\%. This corresponds to a +0.03\% degradation compared to the quantized baseline, proving that our hardware optimizations have low impact on the model's accuracy.

\subsection{Ablation Study}

\subsubsection{LTM Effects}
\begin{figure}[h]
    \centering
    \includegraphics[width=0.8\linewidth]{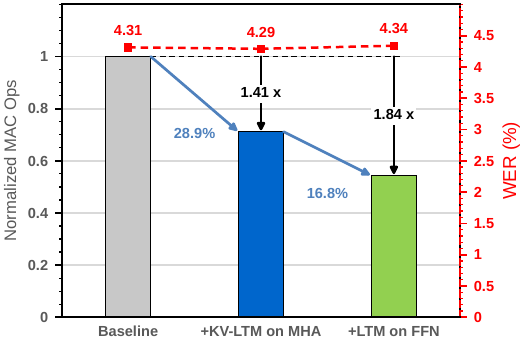}
    \caption{The effect of LTM on the normalized MAC operations and WER.}
    \label{fig:LTM_effect}
\end{figure}
Fig.~\ref{fig:LTM_effect} shows the detailed breakdown of the LTM effect on MAC operations and WER increase.
Applying KV-LTM to the MHA module alone reduces the required MAC operations, whereas applying LTM to both modules yields the largest reduction. Importantly, by leveraging the potential of audio features, this computation reduction only results in a marginal increase in WER, indicating that the lower computational complexity does not significantly degrade recognition accuracy. Overall, applying LTM to both MHA and FFN reduces the required inference operations by $45.7\%$ with only $0.03\%$ WER degradation, demonstrating that LTM is an effective and practical algorithm-level optimization for speech recognition.
\subsubsection{Window Size Effects}
\label{subsec:window_results}
\begin{table}[!h]
    \caption{Comparison of window sizes under a 50\% merging ratio.}
    \centering
    \resizebox{\linewidth}{!}{
    
    \begin{tabular}{ccccccc}
        \toprule
        \multirow{2}{*}{$w$} & WER & $\Delta$WER\textsuperscript{1} & Sim. MAC & Ratio to & Buffer\textsuperscript{2} & TMU \\
         & (\%) & (\%) & (M/layer) & Q proj. (\%) & (KB) & array \\
        \midrule
        2\textsuperscript{a} & 4.89 & +0.57 & 0.77 & 0.20 & 1 & $1\times1$ \\
        4 & 4.76 & +0.45 & 1.54 & 0.39 & 2 & $2\times2$ \\
        8 & 4.58 & +0.27 & 3.07 & 0.78 & 4 & $4\times4$ \\
        \textbf{16} & \textbf{4.34} & \textbf{+0.03} & \textbf{6.14} & \textbf{1.56} & \textbf{8} & $\mathbf{8\times8}$ \\
        32 & 4.23 & $-$0.08 & 12.3 & 3.13 & 16 & $16\times16$ \\
        64 & 5.13 & +0.81 & 24.6 & 6.25 & 32 & $32\times32$ \\
        128 & 5.17 & +0.85 & 49.2 & 12.5 & 64 & $64\times64$ \\
        256 & 5.16 & +0.84 & 98.3 & 25.0 & 128 & $128\times128$ \\
        Global\textsuperscript{b} & 4.96 & +0.65 & 576 & 146.5 & 750 & $750\times750$ \\
        \bottomrule
    \end{tabular}
    
    }
    \label{tab:window}

\vspace{0.5ex}
\raggedright\scriptsize

\textsuperscript{1} Relative to the quantized baseline without LTM (4.31\%), computed before rounding.

\textsuperscript{2} One window of input tokens in INT8.

\textsuperscript{a} Adjacent matching as in A-ToMe~\cite{atome}.
\textsuperscript{b} Matching over the entire sequence as in FastAST~\cite{fastast}.

\end{table}

Table~\ref{tab:window} shows the effect of the window size on WER and merging cost under the same 50\% merging ratio. Enlarging the window from 2 tokens, i.e., the adjacent matching of A-ToMe, to 16 tokens reduces the WER degradation from 0.57\% to 0.03\%, since each source has more candidates to match. The WER reaches its minimum at 32 tokens but degrades by 0.81--0.85\% for 64 to 256 tokens and by 0.65\% for global matching as in FastAST, because a wider range allows a source to be merged with a similar but temporally distant token. Meanwhile, the merging cost grows with the window size: 32 tokens already double the window buffer and quadruple the TMU array, and global matching raises the similarity computation to 146.5\% of the Q projection. Therefore, the 16-token window provides the best tradeoff between accuracy and hardware cost.
\subsubsection{EMA Reduction}
\begin{figure}[!h]
    \centering
    \includegraphics[width=1\linewidth]{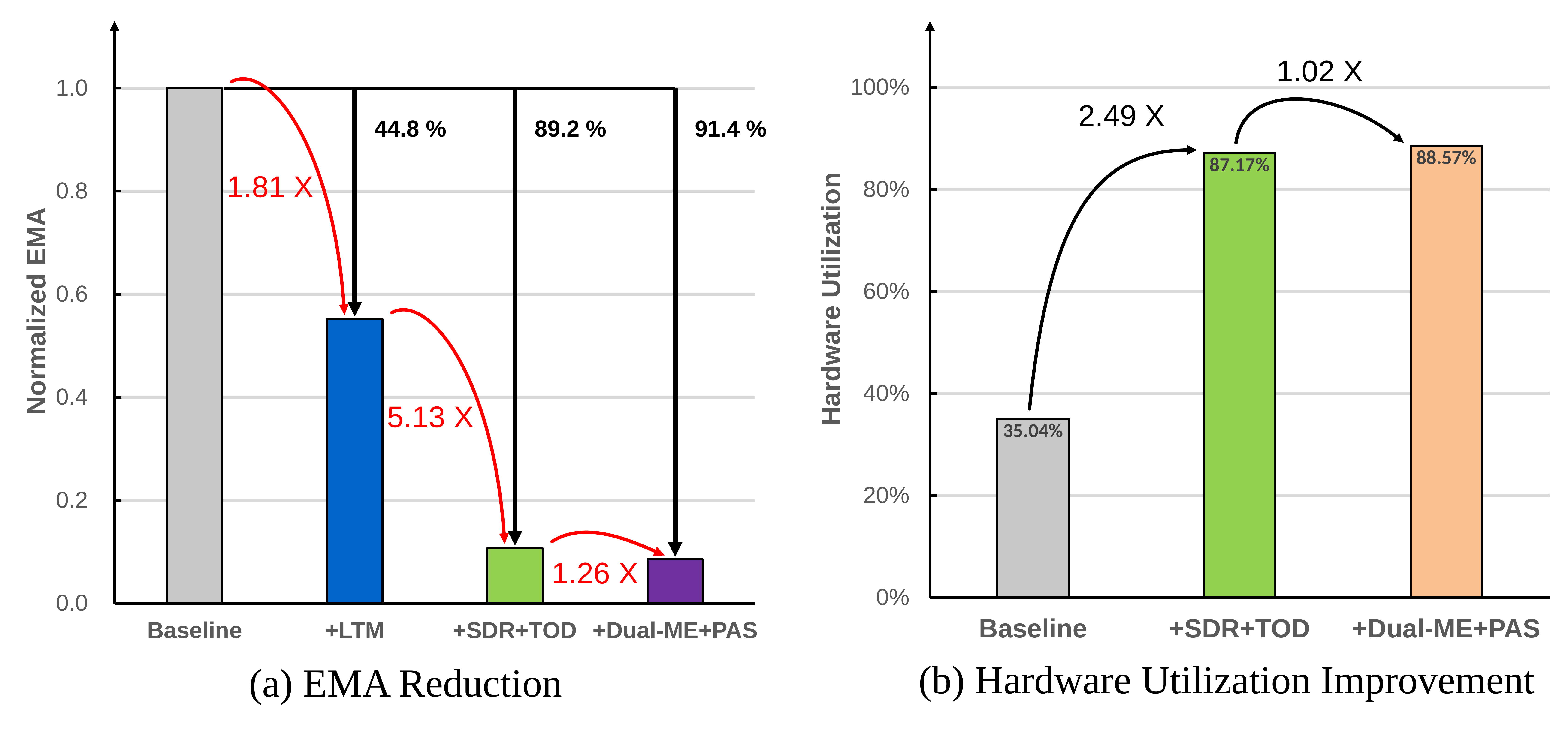}
    \caption{Ablation study of the proposed techniques on (a) reduction of EMA and (b) improvement of hardware utilization.}
    \label{fig:EMA_HWU}
\end{figure}
Fig.~\ref{fig:EMA_HWU} shows the contribution breakdown of the EMA reduction.
To ensure a fair comparison, the baseline is defined as the original model executed on an accelerator with the same number of MACs, where the MACs are organized as a conventional systolic-array architecture. However, the two are not compared at the same on-chip memory capacity. The baseline has 152~KB, $1.46\times$ the 104~KB of the proposed design, and differs from it mainly in the allocation: 128~KB of the baseline holds partial sums, whereas 64~KB of the proposed design holds input tiles. As shown in the figure, first, by exploiting the redundancy in speech features, LTM reduces $44.8\%$ of EMA compared with the baseline. Second, with the computational scheduling, including spatial data reuse and the proposed dataflow, EMA has been further reduced by $80.5\%$ relative to algorithm-level optimization alone. Finally, with the proposed dual-engine architecture, the overall EMA reduction reaches $11.68\times$ relative to the baseline. Overall, EMA has been reduced by $91.4\%$ with the proposed holistic co-design across different levels.
\subsubsection{Hardware Utilization}

Fig.~\ref{fig:EMA_HWU} shows the contribution breakdown for hardware utilization. To improve hardware utilization, SDR reduces repeated data access across multiple computing blocks within each ME, while each computing block adopts TOD to align the processing granularity imposed by LTM's window size. The combination of these two designs alleviates idle stages by reducing repeated data access and avoiding cross-block data transfer, thereby improving utilization by $2.49\times$ over the baseline. In addition, PAS operates the two MEs in parallel or in a pipeline based on the corresponding inference phase to maximize hardware utilization. Overall, with the intra-ME dataflow and inter-ME scheduling, the hardware utilization reaches $88.6\%$, which is approximately $2.5\times$ higher than that of the baseline.

\subsubsection{The Ablation Studies on Benchmark Latency and Energy}
\begin{figure}[h]
    \centering
    \includegraphics[width=1\linewidth]{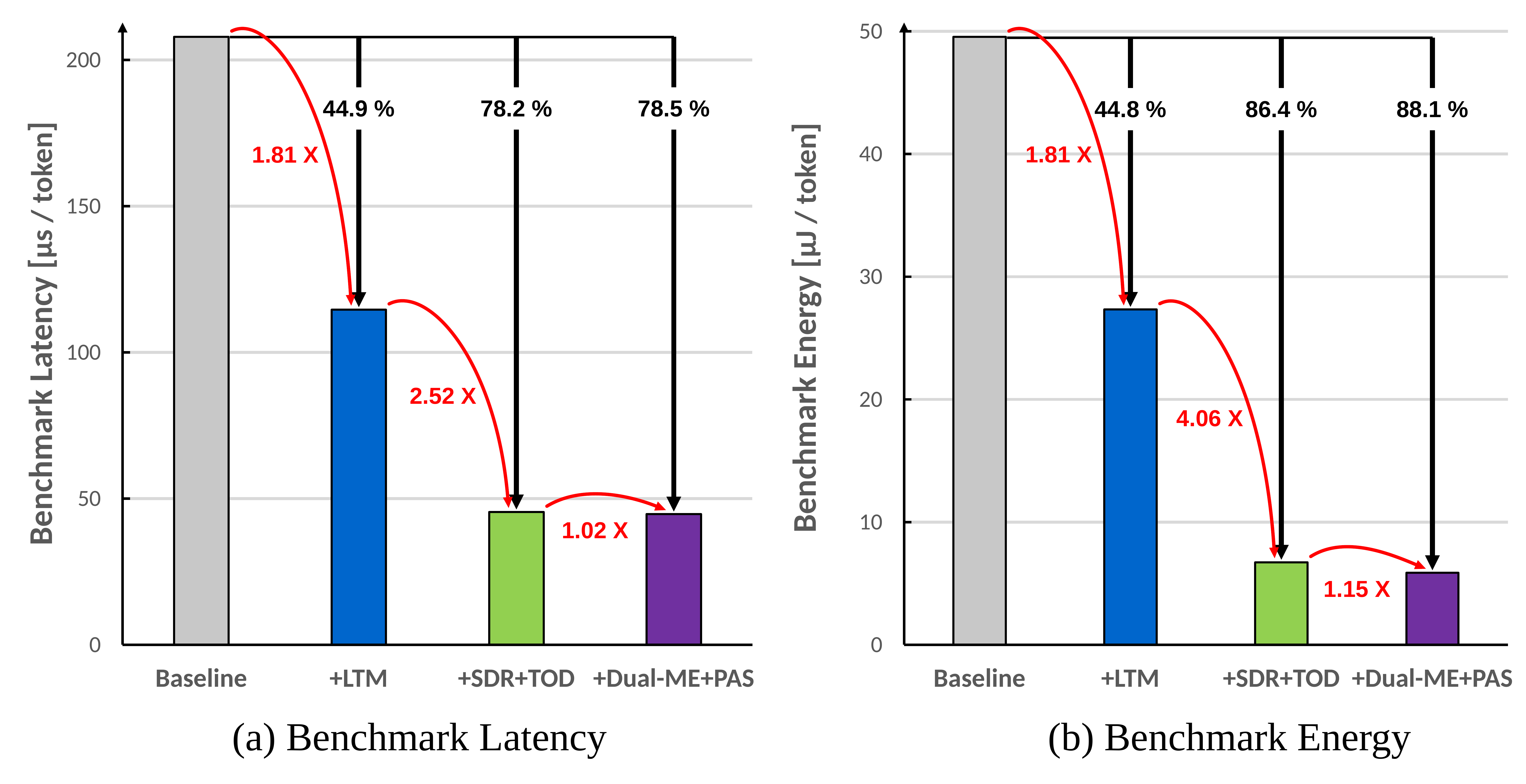}
    \caption{Ablation study of the benchmark (a) latency and (b) energy for the proposed accelerator.}
    \label{fig:BLE_abl}
\end{figure}

Fig.~\ref{fig:BLE_abl} summarizes how each level of the proposed co-design contributes to end-to-end system efficiency. Starting from the baseline architecture, applying LTM alone already reduces benchmark latency and energy by $44.9\%$ and $44.8\%$, respectively, because token reduction directly lowers the amount of computation and memory traffic. When SDR and TOD are further enabled, the benefit becomes much larger: the benchmark latency reduction reaches $78.2\%$, while the benchmark energy reduction reaches $86.4\%$. This result indicates that, beyond reducing the total operation count, the proposed dataflow substantially improves data reuse and suppresses external memory access overhead, thereby translating the algorithm-level gain into a much larger system-level improvement.

The final improvement comes from Dual-ME and PAS, which further reduce benchmark latency and energy by improving execution efficiency on the already-optimized workload.
With the incorporation of these two optimizations, the total reduction in benchmark latency and energy has been pushed to $78.5\%$ and $88.1\%$, respectively.
Although this final step provides a smaller incremental gain than SDR and TOD, it is still important because it improves the execution efficiency of the already-optimized workload by reducing inter-stage stalls and sustaining higher hardware utilization. In terms of multiplicative improvement, the latency is reduced by $1.81\times$ with LTM, then by another $2.52\times$ with SDR and TOD, and finally by $1.02\times$ with Dual-ME and PAS. Similarly, the benchmark energy is improved by $1.81\times$, $4.06\times$, and $1.15\times$ across the same steps. Overall, these results confirm that the largest system-level benefit comes from combining algorithm-level workload reduction with dataflow-level EMA suppression, while the proposed architecture- and scheduling-level optimizations provide the additional refinement needed to reach the final low-latency and low-energy operating point.

\section{Conclusion}
\label{sec:con}
This paper presents a low-power ASR accelerator that adopts KV-LTM for lower complexity and dual engines with spatial data reuse and phase-aware scheduling for higher utilization and lower EMA. The required partial-sum buffer size is further reduced with the tile-based outer-product dataflow. The 16-nm implementation at 1~GHz consumes 60.6~mW of power with a 0.386-mm$^2$ core area and incurs only a 0.03\% WER increase, achieving higher energy and area efficiency than prior works at the core level. When accounting for EMA, our design achieves $27.2~\mu\mathrm{s}$/token and $4.74~\mu\mathrm{J}$/token for a 128-token input, which are 8.6 $\sim$ 10.8$\times$ lower in latency and 1.08 $\sim$ 3.1$\times$ smaller in energy consumption than the previous designs.
Additionally, the proposed design can be applied to other Transformer-based ASR models with an encoder--decoder structure, such as other Whisper models.
The acceleration of the decoder and further power reduction through voice activity detection and model compression methods can be explored in future work.

\bibliographystyle{IEEEtran}
\bibliography{IEEEabrv,bib/ieeeBSTcontrol,bib/thesis}

\begin{IEEEbiography}[{\includegraphics[width=1in,height=1.25in,clip,keepaspectratio]{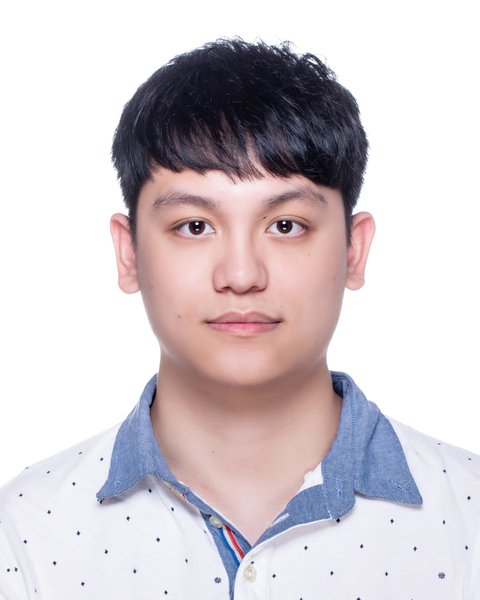}}]{Tseng-Jen Li}
received the B.S. degree in physics with a double specialty in electrical engineering from National Tsing Hua University, Hsinchu, Taiwan, in 2021. He is currently pursuing the Ph.D. degree in electronics engineering with National Yang Ming Chiao Tung University. His research interests include automatic speech recognition, high-performance AI accelerators, hardware-software co-design, and VLSI design.
\end{IEEEbiography}

\begin{IEEEbiography}[{\includegraphics[width=1in,height=1.25in,clip,keepaspectratio]{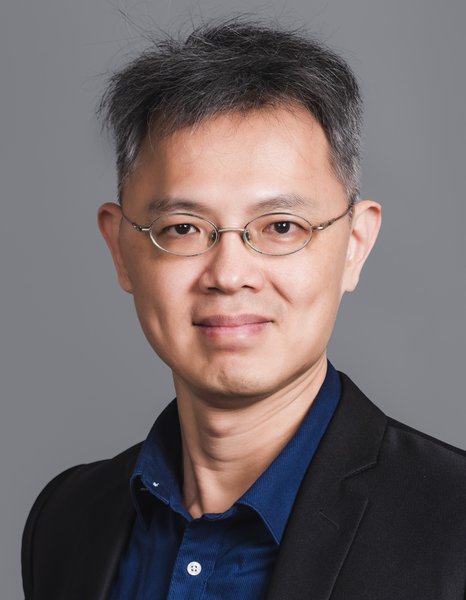}}]{Tian-Sheuan Chang}
(S'93--M'06--SM'07) received the B.S., M.S., and Ph.D. degrees in electronic engineering from National Chiao-Tung University (NCTU), Hsinchu, Taiwan, in 1993, 1995, and 1999, respectively.

From 2000 to 2004, he was a Deputy Manager with Global Unichip Corporation, Hsinchu, Taiwan. In 2004, he joined the Department of Electronics Engineering, NCTU (as National Yang Ming Chiao Tung University (NYCU) in 2021), where he is currently a Professor. In 2009, he was a visiting scholar in IMEC, Belgium. His current research interests include system-on-a-chip design, VLSI signal processing, and computer architecture.

Dr. Chang has received the Excellent Young Electrical Engineer from Chinese Institute of Electrical Engineering in 2007, and the Outstanding Young Scholar from Taiwan IC Design Society in 2010. He has been actively involved in many international conferences as an organizing committee or technical program committee member.
\end{IEEEbiography}

\end{document}